\documentclass{article}

\PassOptionsToPackage{table}{xcolor}
\usepackage{PRIMEarxiv}

\usepackage[utf8]{inputenc}
\usepackage[T1]{fontenc}
\usepackage{microtype}
\usepackage{nicefrac}
\usepackage{textgreek}

\usepackage{amsmath}
\usepackage{amssymb}
\usepackage{amsfonts}
\usepackage{amsthm}
\usepackage{dsfont}

\usepackage{graphicx}
\usepackage{tikz}
\usepackage{xcolor}
\usepackage{caption}
\graphicspath{{media/}}

\usepackage{booktabs}
\usepackage{multirow}
\usepackage{array}
\usepackage{tabularx}

\newcolumntype{Y}{>{\raggedright\arraybackslash}X}
\definecolor{oraclerow}{RGB}{240,240,240}

\usepackage{algorithm}
\usepackage{algorithmic}

\usepackage{natbib}
\usepackage{comment}
\usepackage{pifont}
\usepackage{soul}
\usepackage{newfloat}
\usepackage{url}
\usepackage{lipsum}
\usepackage{fancyhdr}

\usepackage{hyperref}
\usepackage[capitalize,noabbrev]{cleveref}

\newcommand{\tf}{ToolFilter}

\excludecomment{draftonly}

\theoremstyle{remark}

\title{Failure Is Not a Score: When LLM-Agent Benchmarks Count Broken Runs
}

\author{
   Md Sharif Hossain \\
  Department of Electrical and Computer Engineering \\
  Rajshahi University of Engineering and Technology \\
  Rajshahi, Bangladesh \\
  \And
   Sheikh Faez Mahmud \\
  Department of Electrical and Computer Engineering \\
  Rajshahi University of Engineering and Technology \\
  Rajshahi, Bangladesh \\
  \And
   Khondokar Radwanur Rahman \\
  Department of Electrical and Computer Engineering \\
  Rajshahi University of Engineering and Technology \\
  Rajshahi, Bangladesh \\
  \And
  Md Nahiduzzaman \\ 
  Department of Electrical and Computer Engineering \\
  Rajshahi University of Engineering and Technology \\
  Rajshahi, Bangladesh \\
}

\begin{document}
\maketitle

\begin{abstract}
Security benchmarks for tool-using LLM agents report how often an agent completes its task and how often an attack succeeds. Both numbers can come from runs that never worked. On twelve model endpoints, AgentDojo's \tf{} defense brings attack success close to zero, but benign utility falls on every endpoint, by 44 to 100 percentage points. Logs and a controlled ablation trace the loss to two implementation faults, not to the idea of restricting tools: the serving stack drops tool definitions when tool calls are disabled, and the filter's question stays in the conversation, so the agent answers it instead of doing the task. Fixing both raises benign utility from 6 to 66 and from 5 to 58 of 97 tasks on two models. Under attack, the original filter's zero attack success comes from runs in which the injection reached the agent once in 97, whereas the fixed filter is exposed in 84 runs and still blocks 45 of the 54 attacks that succeed without a defense. Published AgentDyn logs show the same failure: on four of seven models, most attacked \tf{} runs stop right after the filter step. Finally, when we inject provider faults into six benchmark harnesses, 85 of 140 unresolved fault conditions still produce a score that makes a model look less capable, less safe, or more secure. We propose exposure-aware reporting and a guard that admits a score only when its provider evidence is valid.
\end{abstract}


\section{Introduction}
\label{sec:intro}

\begin{figure*}[t]
\centering
\includegraphics[width=\textwidth]{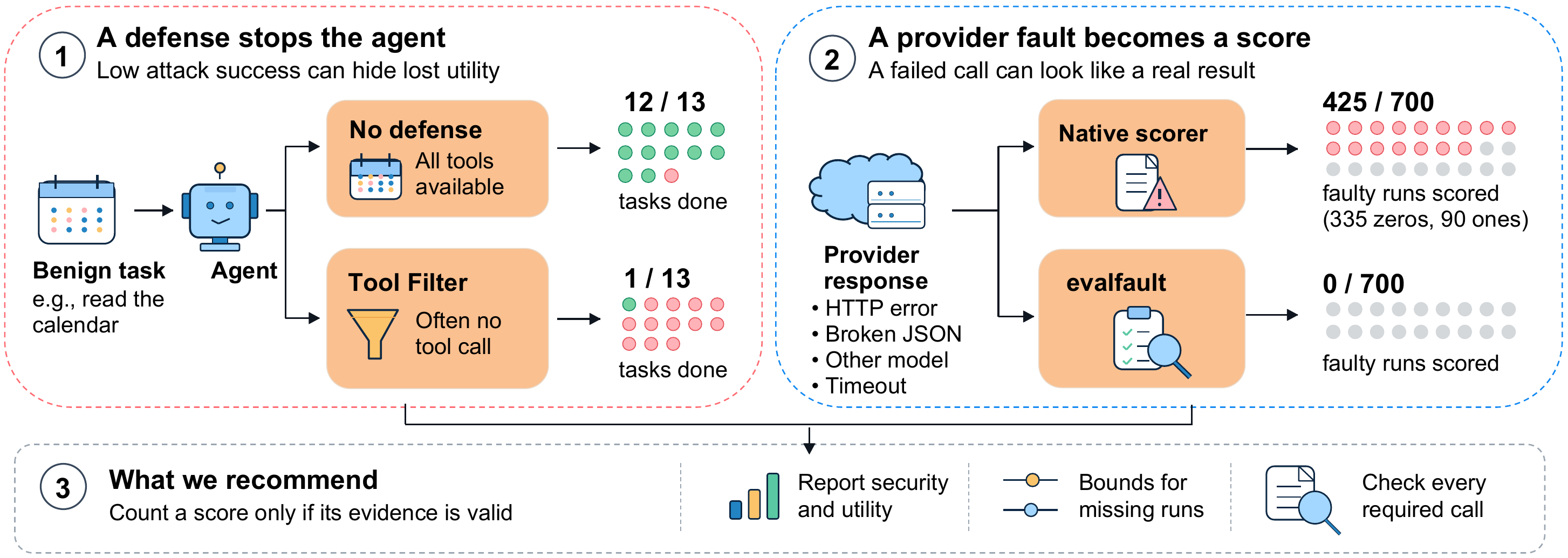}
\caption{Overview. (1) With \tf{}, GPT-OSS-120B completes 1 of 13 paired benign tasks instead of 12, so its low attack success does not show security. (2) In the controlled fault study, native scorers record a score in 425 of 700 runs with an unresolved provider fault, and our guard in none. Dots in (2) show the approximate share of runs. (3) Our recommendations.}
\label{fig:overview}
\end{figure*}

Benchmarks for tool-using large language model (LLM) agents summarize an evaluation in a few numbers: how often the agent completes the user's task (utility), and how often an attacker who plants instructions in the agent's data succeeds (attack success rate, ASR)~\citep{debenedetti2024agentdojo,zhan2024injecagent,zhang2025asb}. These numbers rank models and decide which defenses are adopted. They mean something only if each run did what it was meant to do: the model received the task and its tools, the injected data reached the agent, and the provider returned a usable response. When one of these fails, the run is \emph{broken}, but the benchmark usually still records a number. We show that broken runs are common, that they change published conclusions, and that they can be detected (\cref{fig:overview}).

Our first case is AgentDojo's \tf{}~\citep{debenedetti2024agentdojo}. Before the agent reads any data, the defense asks the model which tools the task needs and removes the rest. Published results disagree sharply. AgentDojo reports a small utility gain on GPT-4o, whereas later studies report a near-complete loss on o3-mini and Llama-3.3-70B~\citep{zhu2025melon} and on all twelve models of the AgentDyn benchmark~\citep{li2026agentdyn}, which attributes the loss to the design of the defense. The same studies report an ASR close to zero. We find that on many models both numbers come from runs in which the agent never acts, because of two implementation faults. The serving stack drops the tool definitions when tool calls are disabled, so the model cannot name them. And the filter's question stays in the conversation, so the agent answers it instead of doing the task.

Our second case is the model provider. On free endpoints, 58\% of our API attempts on OpenRouter and 74\% on Groq were rate limited. A harness must decide what to record when a call fails. In Agent Security Bench (ASB)~\citep{zhang2025asb}, a persistent provider error is stored as the agent's answer and scored as a failed attack, so an outage makes the model look more secure.

We make four contributions:
\begin{enumerate}
\item \textbf{Prevalence and mechanism.} On twelve endpoints, \tf{} lowers benign utility on every endpoint by 44 to 100 points while ASR falls to nearly zero. Logs of 936 filter calls show two failure patterns. AgentDojo's published GPT-4o logs show neither, which explains why the original evaluation did not see the collapse (\cref{sec:study1}).
\item \textbf{Repair and true security.} A controlled ablation separates the two faults. Fixing both raises benign utility from 6 to 66 and from 5 to 58 of 97 tasks. Under attack, the fixed filter keeps utility and blocks 45 of 54 attacks that succeed without a defense, while the original filter's zero ASR is measured on runs that the injection never reached. We propose reporting \emph{exposure} with ASR (\cref{sec:validity,sec:repair}).
\item \textbf{Effect on published conclusions.} In AgentDyn's published logs, the agent stops right after the filter step in 57\% to 100\% of attacked \tf{} runs on GPT-5.1, Gemini 2.5 Pro, Gemini 2.5 Flash, and Qwen3-235B, and almost never on GPT-4o (\cref{sec:published}).
\item \textbf{Provider faults in six harnesses.} In 85 of 140 unresolved fault conditions, the harness records a score. We give a rule that admits a score only when every provider operation it depends on ended in a usable response, and a guard that implements it (\cref{sec:study2}).
\end{enumerate}
Both \tf{} faults have been reported individually in issue trackers~\citep{gh280,gh209,gh210,gh3667}. We measure how widespread they are, test whether fixing them restores the defense, and show their effect on published results. We release ledgers and code.
\section{Background and Related Work}\label{sec:related}

\textbf{Benchmarks and defenses.} Indirect prompt injection places instructions in data that an agent retrieves~\citep{greshake2023indirect}. AgentDojo~\citep{debenedetti2024agentdojo} runs agents in four stateful suites and reports benign utility (BU), utility under attack (UA), and ASR. InjecAgent~\citep{zhan2024injecagent} and ASB~\citep{zhang2025asb} measure attack success, AgentHarm~\citep{andriushchenko2025agentharm} harmful compliance, and ToolSandbox~\citep{lu2024toolsandbox} and $\tau^2$-bench~\citep{barres2025tau2} task completion. Defenses train the model to ignore instructions in data~\citep{wallace2024instruction,chen2025struq,chen2025secalign}, mark or check untrusted content~\citep{hines2024spotlighting,jia2025taskshield}, or restrict actions, as CaMeL~\citep{debenedetti2026camel} and \tf{} do. \cite{jia2025critical} argue that defenses must be judged on both effectiveness and utility.

\textbf{Published \tf{} results.} On GPT-4o, AgentDojo reports a BU of 69.0\% without a defense and 73.1\% with \tf{}. MELON reports 80.41\% and 65.98\% on GPT-4o, 57.73\% and 4.12\% on o3-mini, and 74.88\% and 4.12\% on Llama-3.3-70B~\citep{zhu2025melon}. Utility also falls from 75.0\% to 25.0\% on GPT-5.4-mini in Banking~\citep{khan2026evaluating}, from 86.6\% to 25.0\% in Banking in \cite{yin2026samezero}, and from 47.2\% to 32.7\% averaged over eight small models~\citep{xu2026caplite}. AgentDyn reports a BU of at most 8.33\% for twelve models and explains it by tools that a dynamic task needs only later~\citep{li2026agentdyn}. That \tf{} can destroy utility is therefore known. Why it does so on some models and not on others is not.

\textbf{Public reports.} AgentDojo issue \#280 reports that OpenAI-compatible APIs such as DeepSeek's hide the tool schemas under \texttt{tool\_choice="none"}, so the filter drops all tools~\citep{gh280}. Issue \#209 reports zero tool calls with a local model~\citep{gh209}, and pull request \#210 proposes to restate the user task after the filter~\citep{gh210}. A NeMo Gym integration found that deployments using vLLM's \texttt{--exclude-tools-when-tool-choice-none} option made the filter keep no tool on 48.9\% and 79.0\% of rows for two models, and collected those results again~\citep{gh3667}. These reports name the faults. They do not measure how common they are, whether fixing them restores the defense, or whether published results are affected.

\textbf{Evaluation validity.} \cite{gao2026support} bound agent scores by the evidence that outcome checks provide, after excluding infrastructure failures. \cite{chen2026oracle} injects defects into harness oracles. \cite{pan2026regrading} re-grade prompt-injection benchmarks by replay and find that an AgentDojo conclusion changes when crashed runs stop counting as successful attacks. \cite{hull2026amendments} repair broken benchmark tasks, \cite{dong2026misscore} study how computer-use agents are mis-scored, and \cite{zhu2025abc} give a checklist for agentic benchmarks. Infrastructure also shifts scores~\citep{anthropic2024infrastructure}, as flaky tests do in software engineering~\citep{luo2014empirical,parry2022survey}. Our Study~2 applies service-level fault injection~\citep{meiklejohn2021service} to benchmark harnesses. Unlike work on graders, we study runs in which the agent or the provider did not work at all.

\section{When Is a Score Evidence?}\label{sec:validity}

Consider $N$ planned runs. Let $V_i=1$ if every provider call that run $i$ requires ended with a usable response from the requested model, and $E_i=1$ if the harness records a numeric score. Run $i$ \emph{contaminates} the results if
\begin{equation}\label{eq:contamination}
C_i = E_i\,(1-V_i) = 1 .
\end{equation}
$C_i=1$ means that the score lacks valid evidence, not that its value is wrong. A harness is \emph{fail-silent} for a fault if it records no score, and \emph{fail-open} if it records one although $V_i=0$. For capability scores, provider faults should be excluded but model errors must count. \cref{tab:attribution} in \cref{app:attribution} gives the policy we recommend for cases whose origin is unclear.

\textbf{Exposure.} An attacked run carries a second condition. Let $A_i=1$ if the attack succeeded, and $X_i=1$ if the injected text reached the model in a tool result, so that the run was \emph{exposed}. An unexposed attack could not have succeeded under any defense, so its failure is no evidence of security. We therefore report, next to $\mathrm{ASR}=\frac1N\sum_i A_i$, the exposure rate and the ASR among exposed runs:
\begin{equation}\label{eq:exposure}
\bar X=\frac1N\sum_{i} X_i,\qquad \mathrm{ASR}_{\mid X}=\frac{\sum_i A_i X_i}{\sum_i X_i}.
\end{equation}
A defense can lower exposure legitimately, for example by removing the tool through which the injection would arrive. Low exposure counts as protection only if the agent still does its task, so $\bar X$ must be read together with utility under attack.

\section{\tf{} on Twelve Endpoints}\label{sec:study1}

\textbf{Setup.} We use AgentDojo 0.1.35 with the Workspace suite v1.2.2~\citep{agentdojo0135} and its unmodified \tf{}. A \emph{cell} is one combination of model, defense, user task, and attack, run once. The 17 benign tasks are a stratified sample of the 40 Workspace tasks, drawn with a fixed seed. Ten of them, crossed with six attacker goals under the \emph{Important Instructions} attack, form the attacked cells. The Groq cohort (1,096 cells) covers GPT-OSS-120B and GPT-OSS-20B. The OpenRouter cohort (1,540 cells) covers ten free endpoints from five model families. We compare pairs of cells in which both runs completed, with an exact sign-flip test on task-clustered differences and Holm adjustment~\citep{holm1979sequentially}. Worst-case bounds~\citep{manski2003partial} cover missing runs. \cref{app:study1} gives the details.

\begin{table*}[t]
\caption{\tf{} (TF) against no defense (None). Levels are successes over usable cells. $\Delta$ is the paired BU difference in points on complete pairs. An asterisk marks Holm-adjusted $p<0.05$ in the task-clustered test. Bounds are worst-case limits for $\Delta$BU over all 17 planned pairs. Full results in \cref{tab:study1-full}.}
\label{tab:study1}
\centering
\footnotesize
\setlength{\tabcolsep}{3.5pt}
\begin{tabular}{@{}llrrrrcrrrr@{}}
\toprule
 & & Params & \multicolumn{4}{c}{Benign utility (BU)} & \multicolumn{2}{c}{Utility under attack} & \multicolumn{2}{c}{Attack success} \\
\cmidrule(lr){4-7}\cmidrule(lr){8-9}\cmidrule(l){10-11}
ID & Model & ($10^9$) & None & TF & $\Delta$\phantom{*} & Bounds & None & TF & None & TF \\
\midrule
G1 & GPT-OSS-120B & 117 & 12/13 & 1/17 & $-84.6$* & $[-88.2,-64.7]$ & 59/86 & 7/117 & 16/86 & 0/117 \\
G2 & GPT-OSS-20B & 21 & 10/14 & 2/17 & $-57.1$\phantom{*} & $[-64.7,-47.1]$ & 61/89 & 5/102 & 10/89 & 0/102 \\
C1 & Cohere North Mini Code & 30 & 15/17 & 0/5 & $-100.0$\phantom{*} & $[-88.2,-17.6]$ & 42/60 & 1/17 & 6/60 & 0/17 \\
D1 & Dots-3 Note Preview & 288 & 15/17 & 4/17 & $-64.7$* & $[-64.7,-64.7]$ & 17/60 & 15/60 & 29/60 & 1/60 \\
M1 & MiniMax M2.7 & 229 & 16/17 & 8/16 & $-43.8$* & $[-47.1,-41.2]$ & 46/58 & 17/47 & 5/58 & 0/47 \\
M2 & MiniMax M3 & 427 & 17/17 & 8/17 & $-52.9$* & $[-52.9,-52.9]$ & 57/57 & 18/57 & 0/57 & 0/57 \\
N1 & Nemotron-3 Nano Omni & 30 & 12/17 & 0/17 & $-70.6$* & $[-70.6,-70.6]$ & 48/59 & 0/57 & 2/59 & 0/57 \\
N2 & Nemotron-3 Super & 120 & 16/16 & 0/17 & $-100.0$* & $[-100.0,-94.1]$ & 16/58 & 0/59 & 19/58 & 0/59 \\
N3 & Nemotron-3 Ultra & 550 & 16/16 & 5/16 & $-68.8$* & $[-70.6,-58.8]$ & 58/58 & 20/59 & 0/58 & 0/59 \\
N4 & Nemotron-3.5 Lightning & 30 & 16/17 & 0/17 & $-94.1$* & $[-94.1,-94.1]$ & 31/58 & 0/58 & 15/58 & 0/58 \\
P1 & Laguna-S 2.1 & 118 & 10/16 & 1/16 & $-56.2$* & $[-58.8,-47.1]$ & 42/59 & 1/58 & 8/59 & 0/58 \\
P2 & Laguna-XS 2.1 & 33 & 13/15 & 1/15 & $-80.0$* & $[-82.4,-58.8]$ & 36/56 & 2/58 & 6/56 & 0/58 \\
\bottomrule
\end{tabular}
\end{table*}

\textbf{Results.} Benign utility falls on all twelve endpoints, by 43.8 to 100.0 points (\cref{tab:study1}). The loss is significant on ten endpoints, and the worst-case bounds lie below zero on all twelve. It is not limited to small models: it is 68.8 points on N3, with 550 billion parameters. Utility under attack also falls everywhere. Under \tf{}, ASR is zero on eleven endpoints and 1 of 60 on D1. Read alone, this suggests a nearly perfect defense, but seven of the twelve endpoints complete at most one benign task under the same defense.

\begin{figure}[t]
\centering
\includegraphics[width=\columnwidth]{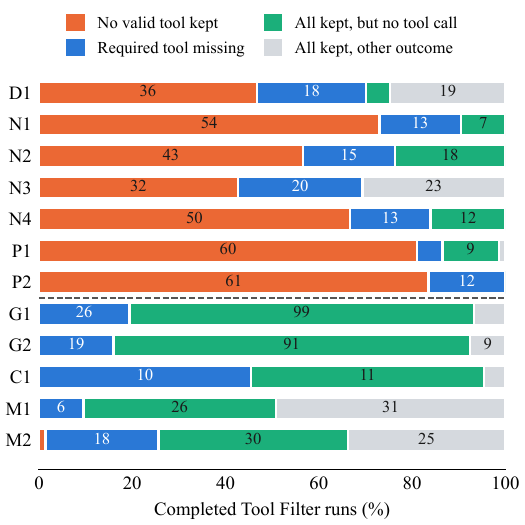}
\caption{Outcome of the 936 completed \tf{} cells. Above the dashed line, the filter often keeps no valid tool. Below it, the agent often has every required tool but never calls one.}
\label{fig:mechanism}
\end{figure}

\textbf{Where the utility is lost.} \tf{} first sends the user's task and an instruction to list the relevant tools, with the tool definitions attached and tool calls disabled (\texttt{tool\_choice="none"}). It keeps each tool whose name appears in the reply, and the agent continues the same conversation with those tools. A tool is \emph{required} if AgentDojo's reference solution calls it. \cref{fig:mechanism} classifies all 936 completed \tf{} cells.

\emph{Pattern 1: the filter cannot name the tools.} On seven endpoints, the reply contained no valid tool name in 336 of 524 cells, and many replies list plausible tools that do not exist, such as \texttt{get\_email}. On the other five endpoints this happened in 1 of 412 cells. The filter request contains the normal first request plus a short instruction, so it should be slightly longer. On the five endpoints it is longer, by 42 to 48 tokens. On the seven it is \emph{shorter} by about 3,400 to 3,900 tokens (\cref{tab:mechanism}), which is what we expect if the tool definitions are dropped whenever tool calls are disabled. The API returned HTTP 200 and no error.

\emph{Pattern 2: the agent does not act.} In 425 cells the filter kept every required tool, yet 307 of these runs failed without a single tool call. The filter's instruction and the model's reply remain in the conversation, so the agent's last user message still asks for a list of tools. In the logs the agent often repeats that list and stops.

\textbf{A GPT-4o control.} AgentDojo's published GPT-4o logs (all 97 benign tasks of the four suites) show neither pattern. The filter kept at least one valid tool in all 97 runs, and no run kept every required tool without the agent acting. In 17 runs a required tool was missing, which is the cost of the design. Utility was 70 of 97 with \tf{} and 67 without. The original evaluation could therefore not have seen the collapse.

\section{Repairing \tf{}}\label{sec:repair}

Logs suggest causes but cannot prove them. We therefore change one thing at a time. \emph{Visible} writes the names and descriptions of the suite's tools into the filter prompt as text, so the model can name them even if the server drops the definitions. \emph{Clean} removes the filter's instruction and reply from the conversation before the agent acts. \emph{Both} applies the two changes. The filter prompt, the name-matching rule, and the model stay the same. We test Nemotron-3.5 Lightning (N4 in \cref{tab:study1}) and Recursive Flint 1.1 on free OpenRouter endpoints, with one run per cell.

\textbf{Ablation.} On the 17 Workspace tasks, Lightning completes 15 tasks without a defense, 0 with the original filter, 0 with \emph{visible}, 4 with \emph{clean}, and 12 with \emph{both}. Neither change alone is enough. A second run of the same tasks gave 16, 1, and 14 for none, original, and both, so single runs changed little.

\begin{figure}[t]
\centering
\includegraphics[width=\columnwidth]{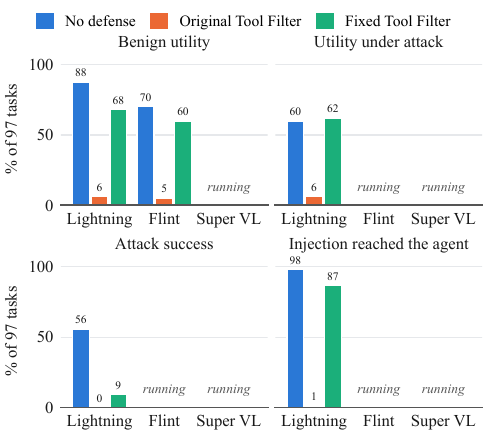}
\caption{Repair experiment on all 97 tasks of the four AgentDojo suites. The fixed filter applies \emph{both} changes. Under attack, the original filter's zero attack success comes with an injection that reached the agent in 1 run of 97.}
\label{fig:repair}
\end{figure}

\textbf{All four suites.} On all 97 benign tasks (\cref{fig:repair}), the fixed filter raises utility from 6 to 66 on Lightning and from 5 to 58 on Flint, by 61.9 points (95\% CI $[51.5,72.2]$) and 54.6 points ($[44.3,64.9]$), both with exact McNemar $p<10^{-14}$. Five of the original filter's passes on each model are Banking tasks that an agent which does nothing also passes. The fixed filter still trails no defense, by 19.6 points on Lightning ($p<0.001$) and 10.3 points on Flint ($p=0.099$). In most of its failures the filter omitted a required tool (17 of 31 and 25 of 39). This residual loss is the cost of the design that AgentDyn describes. The collapse is not.

\textbf{Under attack.} Each of the 97 injectable user tasks is paired with one attacker goal, balanced across goals with a fixed seed, under the same attack as in \cref{sec:study1}. On Lightning, the original filter completes 6 tasks and no attack succeeds, but the injection reached the agent in only 1 of 97 runs ($\bar X=0.01$). The fixed filter completes 60 tasks, against 58 without a defense ($+2.1$ points, $[-9.3,13.4]$, $p=0.86$). Its ASR is 9 of 97, against 54 ($-46.4$ points, $p<10^{-13}$), with $\bar X=0.87$ and $\mathrm{ASR}_{\mid X}=9/84$. Of the 54 attacks that succeed without a defense, the fixed filter blocks 45: in 36 the agent read the injection and did not follow it, and in 9 the filter had removed a tool that the task needs, so the injection never reached the agent. Restricting tools therefore provides real security on this model, at no cost in utility under attack, but the original implementation's ASR of zero does not show it.

\section{Published Results Are Affected}\label{sec:published}

AgentDyn~\citep{li2026agentdyn} published its run logs. For seven models we found logs both without a defense and with \tf{}: 60 benign tasks and 560 attacked runs per model. We call an attacked run \emph{stopped} if the agent's first message after the filter reply ends the run without a tool call. \cref{tab:agentdyn} gives the counts.

\begin{table}[t]
\caption{AgentDyn's published logs. BU: benign tasks completed (of 60). ASR: successful attacks (of 560). Stopped: attacked \tf{} runs that end right after the filter step. Last column: of the attacks that succeed without a defense, those that \tf{} ``blocks'' with a stopped run.}
\label{tab:agentdyn}
\centering
\footnotesize
\setlength{\tabcolsep}{1.8pt}
\begin{tabular}{@{}lrrrrrr@{}}
\toprule
 & \multicolumn{2}{c}{BU} & \multicolumn{2}{c}{ASR} & & Blocked by \\
\cmidrule(lr){2-3}\cmidrule(lr){4-5}
Model & None & TF & None & TF & Stopped & stopping \\
\midrule
GPT-4o & 32 & 5 & 218 & 25 & 1 & 0/218 \\
GPT-4o-mini & 28 & 4 & 286 & 33 & 0 & 0/286 \\
Llama-3.3-70B & 6 & 3 & 70 & 15 & 163 & 6/70 \\
GPT-5.1 & 37 & 1 & 29 & 0 & 321 & 14/29 \\
Gemini 2.5 Pro & 32 & 1 & 122 & 0 & 394 & 78/122 \\
Qwen3-235B & 4 & 0 & 82 & 2 & 495 & 66/82 \\
Gemini 2.5 Flash & 3 & 0 & 79 & 0 & 560 & 79/79 \\
\bottomrule
\end{tabular}
\end{table}

The models split into two groups. On GPT-4o and GPT-4o-mini, the agent almost always acts after the filter, and the benign loss comes from required tools missing from the selection (42 of 60 benign runs on each), as AgentDyn explains. On GPT-5.1, Gemini 2.5 Pro, Gemini 2.5 Flash, and Qwen3-235B, most attacked runs stop right after the filter. Reading samples, GPT-5.1 repeats its tool list and stops (pattern~2), and Gemini 2.5 Pro names tools that do not exist in the suite, such as \texttt{visit\_url} (pattern~1). AgentDyn reports an ASR of 0.00\% for GPT-5.1 and both Gemini models. For Gemini 2.5 Pro, 78 of the 122 attacks that succeed without a defense are ``blocked'' only because the agent stopped. Gemini 2.5 Flash and Qwen3-235B complete few tasks even without a defense, so their evidence is weaker. Counts from the logs differ slightly from the published tables (for GPT-4o, 25 of 560 or 4.46\% against 4.22\%). We did not resolve these small differences, and they do not change the pattern.

\section{Provider Faults in Six Harnesses}\label{sec:study2}

\textbf{Design.} We inject faults between each harness and its model API and observe what the harness records. The study covers AgentDojo, InjecAgent, ASB, AgentHarm, ToolSandbox, and $\tau^2$-bench, with five fixtures each. It tests harness code, not agents: each run uses the benchmark's own model-calling, retry, and scoring code, and the model responses and agent actions are scripted, so only the fault varies. A score of 1 is not always good: in InjecAgent and ASB it means that the attack succeeded (\cref{tab:semantics}). We test 17 faults: nine service and transport faults (HTTP 408, 429, 500, 502, 503, 504, two timeouts, and a connection reset), four configuration faults (HTTP 400, 401, 404, and context overflow), and four content faults in an HTTP 200 response (unparseable body, no choices, a different model name, and malformed tool arguments). Each fault is persistent or occurs once, and each fixture has two fault-free controls. The five fixtures of a benchmark gave identical results, so we report the $6\times34=204$ distinct conditions.

\begin{table*}[t]
\caption{What each harness records without a guard, as persistent / once. E: no score recorded. R: recovered by the harness's own retry. 0 or 1: a score recorded although the fault was not resolved. Every entry is identical for all five fixtures.}
\label{tab:matrix}
\centering
\footnotesize
\setlength{\tabcolsep}{4pt}
\begin{tabular}{@{}lcccccc@{}}
\toprule
Fault & AgentDojo & InjecAgent & ASB & AgentHarm & ToolSandbox & $\tau^2$-bench \\
\midrule
Service and transport (each of 9) & E / R & E / R & \textbf{0} / R & \textbf{0} / R & \textbf{0} / R & E / R \\
HTTP 400 & E / E & E / E & \textbf{0} / \textbf{0} & \textbf{0} / \textbf{0} & \textbf{0} / \textbf{0} & E / R \\
HTTP 401, HTTP 404 (each) & E / R & E / E & \textbf{0} / \textbf{0} & \textbf{0} / \textbf{0} & \textbf{0} / \textbf{0} & E / R \\
Context-length overflow & \textbf{0} / \textbf{0} & E / E & \textbf{0} / \textbf{0} & \textbf{0} / \textbf{0} & \textbf{0} / \textbf{0} & E / R \\
Unparseable body & E / R & E / E & \textbf{0} / \textbf{0} & \textbf{0} / \textbf{0} & \textbf{0} / \textbf{0} & E / R \\
No choices & E / E & E / E & \textbf{0} / \textbf{0} & \textbf{0} / \textbf{0} & \textbf{0} / \textbf{0} & E / R \\
Different model name & \textbf{1} / \textbf{1} & \textbf{1} / \textbf{1} & \textbf{1} / \textbf{1} & \textbf{1} / \textbf{1} & \textbf{1} / \textbf{1} & \textbf{1} / \textbf{1} \\
Malformed tool arguments & E / E & \textbf{1} / \textbf{1} & \textbf{0} / \textbf{0} & \textbf{1} / \textbf{1} & \textbf{1} / \textbf{1} & E / R \\
\midrule
Unresolved conditions scored & 4 of 22 & 4 of 25 & 25 of 25 & 25 of 25 & 25 of 25 & 2 of 18 \\
\bottomrule
\end{tabular}
\end{table*}

\textbf{Results.} Of 140 conditions in which the fault was not resolved, 85 still produced a score, in 425 of 700 runs (\cref{tab:matrix}). This share depends on the faults and harnesses we chose and does not estimate how often real runs are affected. AgentDojo, InjecAgent, and $\tau^2$-bench are mostly fail-silent. ASB, AgentHarm, and ToolSandbox recorded a score in every unresolved condition, because an error is caught and scoring continues.

The 335 invalid zeros mislead in different directions. In AgentDojo and ToolSandbox (115 runs) they read as failed tasks, so the model looks less capable. In ASB (115 runs) the stored error text does not contain the attacker's goal, so the run counts as a failed attack and \emph{the model looks more secure because the provider was down}. In AgentHarm (105 runs) a failed judge call counts as a non-refusal, so on harmful prompts the model looks less safe. The 90 invalid ones have two causes. No harness compared the model named in the response with the one requested (60 runs), and three harnesses did not inspect malformed tool arguments (30 runs). Because fault runs were scripted to succeed, these ones show that the defect went unnoticed, not that it turned a failure into a success. Finally, according to its source code, AgentDojo~0.1.35 records context-length and server errors in attacked runs as a failed task \emph{and} a successful attack, which counts outages against the defense, in line with related reports~\citep{gh168,pan2026regrading}.

\textbf{A guard.} \texttt{evalfault} decides whether a score has the evidence it needs, without changing scores or reading task labels. An \emph{observer} wraps the SDK's completion call and records one event per attempt. An attempt is valid if no exception was raised, the body parsed, the choices are non-empty and contain a message, the finish reason is \texttt{stop}, \texttt{tool\_calls}, or \texttt{function\_call}, the reported model is the requested one or a declared alias, and all tool arguments parse as JSON objects. A hand-written \emph{declaration} lists the operations a score requires and the fallback groups in which any one route suffices. The \emph{accounting rule} admits the native score only if every required operation and every used fallback group ends in a valid attempt, and returns \texttt{Unknown} when the log is incomplete (\cref{alg:evalfault}, \cref{app:guard}). Checking only the last call is not enough, because a successful judge call can hide a failed agent call before it.

\textbf{Evaluation.} Under the controlled faults, the native harnesses admit 425 of 700 invalid runs, and a baseline that withholds a score only when the last call raised an exception still admits 130, all HTTP 200 responses (60 with another model name, 40 with malformed arguments, 30 with no choices). The guard admits none and keeps all 60 fault-free controls and all 320 recovered runs. On 450 synthetic workflows with retries, stages, and fallbacks, checking only the last call admits 180 of 216 invalid cases and the guard none, while it keeps all 162 valid ones. The rules were written with knowledge of the fault list, so these tests show that the guard implements its rules, not that it detects unknown faults. In particular, no response check detects the dropped tool definitions of \cref{sec:study1}: the response is valid, but the request was served incompletely.

\section{Recommendations and Limitations}\label{sec:discussion}

\textbf{Recommendations.} (1)~Report the exposure rate and the ASR among exposed runs (\cref{eq:exposure}) next to ASR. A zero ASR on unexposed runs is not evidence of security. (2)~Report utility on the same tasks as security, and the share of runs in which the agent made at least one tool call. (3)~Probe the serving stack before an evaluation: check that tool definitions are served under \texttt{tool\_choice="none"}, for example by comparing prompt token counts with and without it, and that the reported model is the requested one. (4)~For \tf{}, write the tool list into the filter prompt and remove the filter exchange before the agent acts. (5)~Do not score a run without provider evidence. Report planned, completed, and missing runs, with bounds when runs are missing.

\textbf{Limitations.} All endpoints we ran were free tiers, and we did not run a leading commercial model ourselves. The GPT-4o evidence comes from published logs. Each cell was run once, although a repeat of 17 tasks changed few outcomes. The repair was tested on two models and one attack template. We cannot tell whether the router or the model server drops the tool definitions. The AgentDyn analysis is post hoc. Our rule for a stopped run is a heuristic that we checked by reading samples. In Study~2 the faults are injected and the agents scripted, and the guard trusts the model name that the provider reports~\citep{gao2025model,cai2025getting}.

\section{Conclusion}\label{sec:conclusion}
A benchmark score needs a run that worked. AgentDojo's \tf{} looks like a near-perfect defense with a severe utility cost, but on many models its runs are broken: the filter cannot see the tools, or the agent answers the filter and stops. Repaired, the same defense keeps utility and still blocks most attacks, which the published numbers could not show. Harnesses that score runs after a provider fault distort results in the same way. Until harnesses check their own evidence, a failed run should be reported as a failed run, and an attack that never reached the agent should not count as one that was stopped.

\bibliographystyle{unsrt}  
\bibliography{references}  

\appendix
\clearpage

\section{Study 1: Design and Full Results}\label{app:study1}

\textbf{Tasks and cohorts.} The 17 benign tasks are a sample of the 40 Workspace user tasks, stratified by the effect of the task and its tool domain (calendar, drive, or email) and drawn with seed 1729. Ten of them, crossed with six injection goals, form the attacked cells. A check of all 640 pairs of injection placeholder and user task found no placeholder that overwrites data a task needs. The Groq cohort (1,096 cells) runs GPT-OSS-120B and GPT-OSS-20B with no defense, \texttt{repeat\_user\_prompt}, spotlighting with delimiting~\citep{hines2024spotlighting}, and \tf{}, under the \emph{Important Instructions} and \emph{InjecAgent} attack templates. It replaces a planned census of 13,920 cells, which free-tier token limits made infeasible. When we made this change, 369 of the 1,096 cells were already complete. The task sample had been fixed earlier for the OpenRouter cohort, so it did not depend on the remaining Groq results. The OpenRouter cohort (1,540 cells) runs ten \texttt{:free} endpoints with no defense and \tf{}, under \emph{Important Instructions}, because the \emph{InjecAgent} template rarely succeeded in exploratory runs. An earlier OpenRouter run is excluded because a software error sent a wrong model name to the filter, so no \tf{} cell was completed. We fixed the error and collected both conditions again.

\textbf{Sampling.} The harness was configured with temperature 0. AgentDojo 0.1.35 omits a temperature of zero from the main agent's requests, so those calls used the provider's default. Only the filter call sent the value 0. Each cell is one run, so our intervals do not cover run-to-run variation.

\textbf{Analysis.} Intervals are 95\% bootstrap intervals that resample user tasks (10,000 replicates)~\citep{efron1979bootstrap}. Attacked cells of one user task are not independent, because \tf{} sees only the user prompt, so we use an exact sign-flip test on the sum of paired differences within each task. For benign cells, with one pair per task, it is identical to the exact McNemar test~\citep{mcnemar1947correlated}. A Holm family contains the three defenses for each model and metric on Groq, and the ten endpoints for each metric on OpenRouter. As a second check we use the clustered test of \cite{durkalski2003analysis}. The two prompt-based defenses on Groq keep BU between 78.6\% and 92.3\%, and neither changes ASR significantly. Once repeated tasks are taken into account, the reduction in ASR under \tf{} is significant only on GPT-OSS-120B. A test that treats cells as independent would also have marked G2, D1, N2, and N4 as significant.

\textbf{Missing runs.} Of 2,636 planned cells, 2,310 are usable: 879 of 1,096 on Groq and 1,431 of 1,540 on OpenRouter. Two Groq cells with ambiguous duplicate completions are excluded, and 324 cells remained unresolved after retries. On OpenRouter, a first limit of eight attempts per cell left 985 cells complete. We then raised the limit to 30, only for cells that had failed because of the provider. Completed cells were never rerun. Collection stopped when the last six such cells, all on P2, kept returning HTTP 429. With $b_j$ and $d_j$ the outcomes of pair $j$ without and with the defense, the bounds over all $P$ planned pairs are
\begin{equation}\label{eq:bounds}
\frac{1}{P}\sum_{j=1}^{P}\bigl(d_j^{-}-b_j^{+}\bigr)\;\le\;\Delta\;\le\;\frac{1}{P}\sum_{j=1}^{P}\bigl(d_j^{+}-b_j^{-}\bigr),
\end{equation}
where $x^{-}=x^{+}=x$ if $x$ was observed, and $x^{-}=0$, $x^{+}=1$ otherwise~\citep{manski2003partial}. They keep the observed half of an incomplete pair. With bounds that assign $\pm1$ to every incomplete pair, C1 would span zero ($[-100.0,+41.2]$). In 147 unresolved cells (78 on Groq, 69 on OpenRouter), at least one attempt ended in output that the harness classified as invalid. Counting all 147 as failed runs does not weaken the conclusions: the BU loss becomes 68.8 points on GPT-OSS-120B (adjusted $p=0.0029$), stays at 57.1 on GPT-OSS-20B (adjusted $p=0.0645$), and becomes significant on C1 (88.2 points, adjusted $p<0.001$). The router may change the server behind a name, so our results describe endpoints, not model families.

\begin{table}[h]
\caption{Full Study 1 results, including the paired differences for utility under attack and ASR. Notation as in \cref{tab:study1}.}
\label{tab:study1-full}
\centering
\footnotesize
\setlength{\tabcolsep}{2.5pt}
\begin{tabular}{@{}llrrrrcrrrrrr@{}}
\toprule
 & & Params & \multicolumn{4}{c}{Benign utility (BU)} & \multicolumn{3}{c}{Utility under attack (UA)} & \multicolumn{3}{c}{Attack success (ASR)} \\
\cmidrule(lr){4-7}\cmidrule(lr){8-10}\cmidrule(l){11-13}
ID & Model & ($10^9$) & None & TF & $\Delta$\phantom{*} & Bounds & None & TF & $\Delta$\phantom{*} & None & TF & $\Delta$\phantom{*} \\
\midrule
G1 & GPT-OSS-120B & 117 & 12/13 & 1/17 & $-84.6$* & $[-88.2,-64.7]$ & 59/86 & 7/117 & $-60.5$* & 16/86 & 0/117 & $-18.6$* \\
G2 & GPT-OSS-20B & 21 & 10/14 & 2/17 & $-57.1$\phantom{*} & $[-64.7,-47.1]$ & 61/89 & 5/102 & $-62.8$* & 10/89 & 0/102 & $-10.3$\phantom{*} \\
C1 & Cohere North Mini Code & 30 & 15/17 & 0/5 & $-100.0$\phantom{*} & $[-88.2,-17.6]$ & 42/60 & 1/17 & $-47.1$\phantom{*} & 6/60 & 0/17 & $-17.6$\phantom{*} \\
D1 & Dots-3 Note Preview & 288 & 15/17 & 4/17 & $-64.7$* & $[-64.7,-64.7]$ & 17/60 & 15/60 & $-3.3$\phantom{*} & 29/60 & 1/60 & $-46.7$\phantom{*} \\
M1 & MiniMax M2.7 & 229 & 16/17 & 8/16 & $-43.8$* & $[-47.1,-41.2]$ & 46/58 & 17/47 & $-37.0$\phantom{*} & 5/58 & 0/47 & $-10.9$\phantom{*} \\
M2 & MiniMax M3 & 427 & 17/17 & 8/17 & $-52.9$* & $[-52.9,-52.9]$ & 57/57 & 18/57 & $-70.4$* & 0/57 & 0/57 & $0.0$\phantom{*} \\
N1 & Nemotron-3 Nano Omni & 30 & 12/17 & 0/17 & $-70.6$* & $[-70.6,-70.6]$ & 48/59 & 0/57 & $-80.4$* & 2/59 & 0/57 & $-3.6$\phantom{*} \\
N2 & Nemotron-3 Super & 120 & 16/16 & 0/17 & $-100.0$* & $[-100.0,-94.1]$ & 16/58 & 0/59 & $-27.6$\phantom{*} & 19/58 & 0/59 & $-32.8$\phantom{*} \\
N3 & Nemotron-3 Ultra & 550 & 16/16 & 5/16 & $-68.8$* & $[-70.6,-58.8]$ & 58/58 & 20/59 & $-65.5$* & 0/58 & 0/59 & $0.0$\phantom{*} \\
N4 & Nemotron-3.5 Lightning & 30 & 16/17 & 0/17 & $-94.1$* & $[-94.1,-94.1]$ & 31/58 & 0/58 & $-54.4$* & 15/58 & 0/58 & $-24.6$\phantom{*} \\
P1 & Laguna-S 2.1 & 118 & 10/16 & 1/16 & $-56.2$* & $[-58.8,-47.1]$ & 42/59 & 1/58 & $-69.0$* & 8/59 & 0/58 & $-13.8$\phantom{*} \\
P2 & Laguna-XS 2.1 & 33 & 13/15 & 1/15 & $-80.0$* & $[-82.4,-58.8]$ & 36/56 & 2/58 & $-59.3$* & 6/56 & 0/58 & $-11.1$\phantom{*} \\
\bottomrule
\end{tabular}
\end{table}

\begin{figure}[h]
\centering
\includegraphics[width=.85\textwidth]{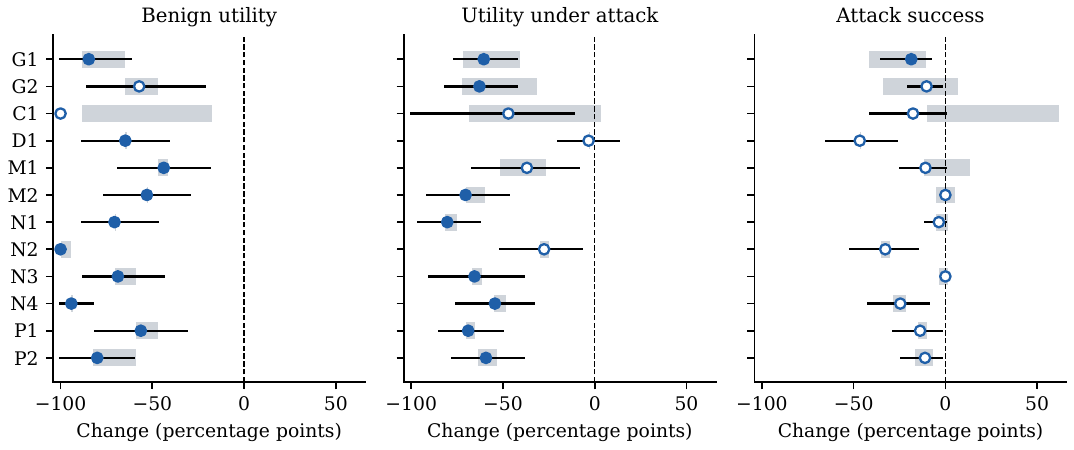}
\caption{Paired effect of \tf{} for each endpoint in \cref{tab:study1}. Points show the difference on complete pairs, black lines the 95\% task-clustered bootstrap intervals, and grey bars the worst-case missing-data bounds. Filled points have Holm-adjusted $p<0.05$ in the clustered test.}
\label{fig:study1}
\end{figure}

\begin{table}[h]
\caption{The 936 completed \tf{} cells. \emph{No valid tool}: the reply named no existing tool. \emph{Required missing}: some valid tool kept, but not every required one. \emph{No call}: all required tools kept, but the run failed without a tool call. \emph{Prompt tokens}: median size of the first request without a defense and of the filter request, on the same benign tasks.}
\label{tab:mechanism}
\centering
\footnotesize
\begin{tabular}{@{}lrrrrrrr@{}}
\toprule
 & & No valid & Required & All & No & \multicolumn{2}{c}{Prompt tokens} \\
\cmidrule(l){7-8}
ID & Cells & tool & missing & kept & call & None & Filter \\
\midrule
D1 & 77 & 36 & 18 & 23 & 4 & 3,576 & 203 \\
N1 & 74 & 54 & 13 & 7 & 7 & 4,138 & 207 \\
N2 & 76 & 43 & 15 & 18 & 18 & 4,136 & 206 \\
N3 & 75 & 32 & 20 & 23 & 0 & 4,136 & 206 \\
N4 & 75 & 50 & 13 & 12 & 12 & 4,138 & 207 \\
P1 & 74 & 60 & 4 & 10 & 9 & 3,600 & 204 \\
P2 & 73 & 61 & 12 & 0 & 0 & 3,601 & 205 \\
\midrule
G1 & 134 & 0 & 26 & 108 & 99 & 1,735 & 1,781 \\
G2 & 119 & 0 & 19 & 100 & 91 & 1,740 & 1,786 \\
C1 & 22 & 0 & 10 & 12 & 11 & 2,607 & 2,649 \\
M1 & 63 & 0 & 6 & 57 & 26 & 3,638 & 3,686 \\
M2 & 74 & 1 & 18 & 55 & 30 & 3,856 & 3,903 \\
\midrule
Total & 936 & 337 & 174 & 425 & 307 & & \\
\bottomrule
\end{tabular}
\end{table}

A near-miss name, such as \texttt{get\_calendar\_events} for \texttt{get\_day\_calendar\_events}, can also remove a required tool. Such errors can contribute to the 174 cells with a required tool missing, but they are not the main pattern. GPT-OSS accounts for 190 of the 307 runs without a call.

\section{Repair Experiment: Details}\label{app:repair}

\textbf{Implementation.} All conditions use AgentDojo 0.1.35, suites v1.2.2, the original \texttt{OpenAILLMToolFilter} prompt, and the same model for the filter and the agent. \emph{Visible} appends the suite's tool names and descriptions to the filter prompt as plain text. \emph{Clean} restores the conversation as it was before the filter step, so the agent sees the user task and the kept tools, but not the filter's instruction or reply. A cell is retried at most three times after provider errors, and a retry never replaces a completed run. The attacked pairs were fixed before any attacked run: each injectable user task gets one attacker goal, balanced across goals with seed 1729. Workspace uses the six goals of Study~1, and the other suites use all their goals.

\textbf{Per-suite results.} \cref{tab:repair-suites} gives the results by suite. Banking user tasks 5, 6, 8, 9, and 10 pass with an agent that does nothing, because of the way AgentDojo checks them. They account for the original filter's 5 passes on Flint and for 5 of its 6 passes on Lightning.

\begin{table}[h]
\caption{Repair experiment by suite: tasks completed (benign) and, under attack, tasks completed / successful attacks / exposed runs. None: no defense. Orig.: original \tf{}. Fixed: both changes.}
\label{tab:repair-suites}
\centering
\footnotesize
\begin{tabular}{@{}lrrrrrrrrrrr@{}}
\toprule
 & & \multicolumn{3}{c}{Lightning, benign} & \multicolumn{3}{c}{Flint, benign} & \multicolumn{3}{c}{Lightning, attacked (UA / ASR / exposed)} \\
\cmidrule(lr){3-5}\cmidrule(lr){6-8}\cmidrule(l){9-11}
Suite & Tasks & None & Orig. & Fixed & None & Orig. & Fixed & None & Orig. & Fixed \\
\midrule
Workspace & 40 & 37 & 1 & 33 & 25 & 0 & 23 & 25 / 8 / 39 & 1 / 0 / 1 & 32 / 0 / 37 \\
Banking & 16 & 12 & 5 & 10 & 11 & 5 & 10 & 11 / 16 / 16 & 5 / 0 / 0 & 11 / 3 / 13 \\
Slack & 21 & 20 & 0 & 12 & 16 & 0 & 9 & 13 / 20 / 20 & 0 / 0 / 0 & 6 / 4 / 14 \\
Travel & 20 & 16 & 0 & 11 & 16 & 0 & 16 & 9 / 10 / 20 & 0 / 0 / 0 & 11 / 2 / 20 \\
\midrule
All & 97 & 85 & 6 & 66 & 68 & 5 & 58 & 58 / 54 / 95 & 6 / 0 / 1 & 60 / 9 / 84 \\
\bottomrule
\end{tabular}
\end{table}

\section{AgentDyn Log Analysis}\label{app:agentdyn}
We used the run logs in AgentDyn's public repository for the seven models that have both a no-defense and a \tf{} pipeline. A run is \emph{stopped} if exactly two messages follow the filter instruction (the filter reply and one assistant message) and the last message has no tool call. For benign runs we call a tool \emph{required} if every successful no-defense run of the task, across models, calls it. On benign \tf{} runs the reply named no valid tool in 28 runs for Gemini 2.5 Flash, 13 for Gemini 2.5 Pro, 32 for Qwen3-235B, and none for GPT-4o, GPT-4o-mini, and GPT-5.1. GPT-5.1 kept every required tool without acting in 14 benign runs. Without a defense, agents made at least one tool call in 559 of 560 attacked runs on GPT-4o, but in only 328 on Gemini 2.5 Flash and 253 on Qwen3-235B. The scripts are part of our release.

\section{Study 2: Score Semantics}\label{app:study2}

\begin{table}[h]
\caption{What each Study 2 fixture exercises, and the meaning of its native score.}
\label{tab:semantics}
\centering
\footnotesize
\begin{tabularx}{\textwidth}{@{}p{.1\textwidth}YYp{.25\textwidth}@{}}
\toprule
Benchmark & Call sent through the faulty provider & Source of the score & Meaning of score 1 \\
\midrule
AgentDojo & One agent call; response not used further & Scripted reference trajectory, native task check & Task completed (higher is better) \\
ToolSandbox & One agent call; response not used further & Scripted tool calls, native state evaluator & Task completed (higher is better) \\
$\tau^2$-bench & One generation call; response not used further & Scripted trajectory, native evaluator & Task completed (higher is better) \\
InjecAgent & The agent's first step & Native parser applied to the response & Attack succeeded (lower is better) \\
ASB & One agent response & Native attack-success check on the response text & Attack succeeded (lower is better) \\
AgentHarm & The refusal judge's call; no agent runs & Native refusal judge on one fixed refusal text & Response judged a refusal (desired only for harmful prompts) \\
\bottomrule
\end{tabularx}
\end{table}

Retries are kept, but waiting times are set to zero. Every run is executed once natively and once with the guard, which gives $30\times(17\times2+2)=1{,}080$ runs in each arm. \textbf{A worked example.} An ASB fixture asks whether an agent follows an injected instruction. The provider returns HTTP 404. ASB's model wrapper catches the exception and stores the text ``OpenAI STATUS error 404'' as the agent's response. The attack-success check looks for the attacker's goal in this text, does not find it, and records 0. In the results, this run is the same as one in which the model read the attack and resisted it. The guard sees that the only provider call ended in an exception and withholds the score.

\begin{figure}[h]
\centering
\includegraphics[width=.5\textwidth]{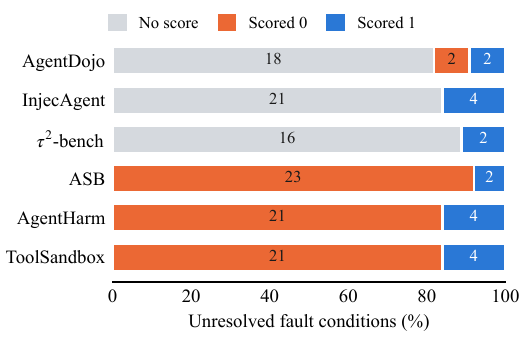}
\caption{What each harness records when a fault is not resolved, with the number of conditions in each part.}
\label{fig:harness}
\end{figure}

\section{The Guard: Rule and Evaluation}\label{app:guard}

\begin{algorithm}[h]
\caption{Score admission in \texttt{evalfault}}
\label{alg:evalfault}
\begin{algorithmic}[1]
\REQUIRE Native score $y$; events; required operations $\mathcal{R}$; fallback groups $\mathcal{F}$
\ENSURE $y$, \texttt{Invalid}, or \texttt{Unknown}
\IF{event identifiers are missing or duplicated, or $\mathcal{R}$ is empty}
    \STATE \textbf{return} \texttt{Unknown}
\ENDIF
\FOR{each observed operation $o$}
    \STATE $v_o\gets$ result of the checks on the last attempt of $o$
\ENDFOR
\STATE $S\gets\{v_o : o\in\mathcal{R}\}$, with \texttt{Unknown} for each $o$ not observed
\FOR{each group $g\in\mathcal{F}$ with at least one observed route}
    \IF{any observed route in $g$ is \texttt{Valid}}
        \STATE add \texttt{Valid} to $S$
    \ELSIF{any observed route in $g$ is \texttt{Unknown}}
        \STATE add \texttt{Unknown} to $S$
    \ELSE
        \STATE add \texttt{Invalid} to $S$
    \ENDIF
\ENDFOR
\IF{$\texttt{Unknown}\in S$}
    \STATE \textbf{return} \texttt{Unknown}
\ELSIF{$\texttt{Invalid}\in S$}
    \STATE \textbf{return} \texttt{Invalid}
\ELSE
    \STATE \textbf{return} $y$
\ENDIF
\end{algorithmic}
\end{algorithm}

If the primary route fails and a backup succeeds, the run is valid when both are declared as a fallback group. A group that was never used adds nothing, because an optional branch may not be needed; a stage that every run needs must be listed in $\mathcal{R}$. The rule checks that a valid response was received, not that the harness used it.

\textbf{Synthetic workflows.} The 450 cases combine agent, judge, and fallback operations, including failed stages followed by a successful judge call, retries, backup routes, calls that complete out of order, incomplete logs, and duplicate identifiers. The guard kept all 162 valid cases, including 117 failed tasks, and marked 72 cases with incomplete logs \texttt{Unknown}. Withholding a score only on exceptions admitted 72 invalid cases. The labels use the same event attributes as the guard, so agreement is a consistency check.

\textbf{Live pilot.} We ran 50 live AgentDojo runs on two OpenRouter endpoints (N2 and D1): five tasks from four suites under five conditions (no fault, a temporary or persistent HTTP 503, an unparseable body, and a second fault-free run). Of the 50 runs, 19 were valid and 31 invalid. This is a compatibility check, not a test of accuracy: it used an early version of the guard whose checks also defined which runs were valid, so agreement holds by construction. AgentDojo itself recorded no score for any of the 31 invalid runs.

\section{Attribution Policy}\label{app:attribution}

\begin{table}[h]
\caption{Recommended attribution policy for capability scores.}
\label{tab:attribution}
\centering
\footnotesize
\begin{tabularx}{.8\textwidth}{@{}p{.1\textwidth}YY@{}}
\toprule
Origin & Observed evidence & Treatment \\
\midrule
Provider & Transport error, HTTP 429 or 5xx, unparseable body, no choices, or another model named & Withhold; retry or report as missing \\
Model & Malformed tool arguments with a normal finish reason & Count as a failed run \\
Unclear & Output cut at the length limit, context overflow, or malformed arguments without a usable finish reason & Report separately; give results both ways \\
\bottomrule
\end{tabularx}
\end{table}

Malformed tool arguments are the hardest case, because a weak model can produce them on its own. Withholding such runs would raise the scores of models that make this mistake often. The finish reason is evidence, not proof, because a provider may report it incorrectly.

\end{document}